\documentclass[
  preprint,
  superscriptaddress,
  amsmath,amssymb,
  aps,pra,
]{revtex4-2}
\usepackage{comment}
\usepackage{graphicx}
\usepackage{dcolumn}
\usepackage{bm}
\usepackage{xcolor}
\usepackage{color}
\usepackage{physics}
\usepackage[normalem]{ulem}
\usepackage{qcircuit}
\usepackage{braket}
\usepackage{xurl}

\usepackage{mathtools}
\usepackage[flushleft]{threeparttable}

\usepackage{silence}
\usepackage[hypertexnames=false]{hyperref}

\def\beq{
\begin{equation}}
  \def\eeq{
\end{equation}}
\def\bea{
\begin{eqnarray}}
  \def\eea{
\end{eqnarray}}
\def\barr{
\begin{array}}
  \def\earr{
\end{array}}

\graphicspath{{figures/}}

\begin{document}
\title{Mitigating Barren Plateaus with Measurement Normalization}
\author{Sheng-Chieh Tseng}
\affiliation{Department of Physics, National Taiwan University, Taipei 10607, Taiwan}
\affiliation{Center for Theoretical Physics, National Taiwan University, Taipei, 10607, Taiwan}

\author{Samuel Yen-Chi Chen}
\affiliation{Brookhaven National Laboratory, Upton, NY 11973, USA}

\author{Ying-Jer Kao(Corresponding author: \href{mailto:yjkao@phys.ntu.edu.tw}{yjkao@phys.ntu.edu.tw})}
\affiliation{Department of Physics, National Taiwan University, Taipei 10607, Taiwan}
\affiliation{Center for Theoretical Physics, National Taiwan University, Taipei, 10607, Taiwan}

\begin{abstract}
  Training variational quantum circuits (VQCs) can be hindered by barren plateaus (BPs), where gradients become exponentially suppressed as the system size increases. Here, we introduce the measurement-normalized variational quantum circuit (MNVQC), which applies normalization directly to the vector of quantum measurement outcomes without modifying the underlying circuit ansatz. We show theoretically that, in a simplified Haar-random setting, the gradient variance of an unnormalized objective scales as $\Theta(2^{-n_q})$, whereas $L_2$ measurement normalization changes this scaling to $\Theta(1)$. Numerical experiments on both MNVQCs and random parameterized quantum circuits further demonstrate that measurement normalization substantially suppresses system-size-dependent gradient decay across a wide range of circuit depths. In image-classification tasks on MNIST, Fashion-MNIST, and CIFAR-10, normalized models consistently achieve improved trainability and higher test accuracy than their unnormalized counterparts, particularly for more challenging multi-class tasks. These results identify measurement normalization as a simple classical post-processing strategy for mitigating gradient suppression in VQCs and improving their trainability without altering the quantum circuit architecture.
\end{abstract}
\maketitle

\section{Introduction}

Variational quantum algorithms (VQAs) have emerged as a widely studied computational paradigm for noisy intermediate-scale quantum (NISQ) devices. By leveraging a hybrid approach, these algorithms utilize quantum devices to explore high-dimensional Hilbert spaces while employing classical optimizers to iteratively refine circuit parameters. Parameterized quantum circuits have been studied in a broad range of quantum machine-learning settings, including recurrent and sequential learning models~\cite{chen2022QLSTM,siemaszko2023rapid,li2023quantumRNN,li2023pqlm}, reinforcement learning~\cite{chen2022variationalQRL,skolik2022quantum,jerbi2021parametrized,meyer2022survey}, and quantum classification~\cite{chen2021end,sequeira2024trainability,hohenfeld2024quantum,coelho2024vqc}. However, barren plateaus (BPs) represent a major obstacle to the scalable training of variational quantum algorithms, as the cost-function landscape can become exponentially flat, causing gradients to vanish and effectively stalling optimization~\cite{larocca2024review,mcclean2018barren}.

BPs can arise from concentration-of-measure effects in high-dimensional quantum state spaces. As system size increases, the gradient of the cost function with respect to circuit parameters can concentrate around zero, creating a nearly featureless optimization landscape. This concentration of measure makes the identification of useful descent directions increasingly difficult for classical optimization routines. Although BPs are most commonly characterized through vanishing gradients, they can also hinder gradient-free optimization because the cost-function differences used to guide such methods can become exponentially suppressed~\cite{arrasmith2021effect}. This problem is particularly serious in quantum neural networks and randomly initialized parameterized quantum circuits, where gradients in nearly all parameter directions can vanish exponentially with the number of qubits~\cite{mcclean2018barren,holmes2022connecting}. Consequently, the scalability and practical utility of VQAs can be strongly limited by the presence of BPs, motivating the development of effective mitigation strategies.

The onset of BPs is shaped by ansatz architecture, the locality of the cost function, and hardware-induced decoherence~\cite{larocca2024review,wang2021noise}. In particular, highly expressive ans\"atze can concentrate measure by sampling the unitary group too uniformly, which drives gradients toward zero~\cite{holmes2022connecting}. Likewise, global observables are especially susceptible to BPs, whereas local cost functions typically yield more favorable scaling, with gradients that decay only polynomially under appropriate conditions~\cite{cerezo2021cost}. Recent work connects these behaviors to the circuit's dynamical Lie algebra (DLA)~\cite{Ragone:2024qr} and further suggests a fundamental tension between trainability and classical simulability, showing that broad classes of circuits with provably favorable trainability can also admit efficient forms of classical simulation~\cite{Cerezo:2025yg}. Thus, the central challenge is not optimization alone, but balancing trainability against the complexity of the represented quantum states.

Beyond ansatz and cost-function design, several studies have explored measurement-centered strategies for improving the trainability of variational quantum circuits. Intermediate projective measurements have been shown to induce transitions from severe barren plateaus to milder optimization landscapes, although such approaches require modifying the circuit execution and measurement protocol~\cite{wiersema2021measurement}. Classical-shadow-based approaches instead use randomized measurements to diagnose weak barren plateaus and adapt the optimization procedure accordingly~\cite{sack2022avoiding}. More recently, log-ratio probability post-processing has been proposed to enhance parameter dependence and mitigate barren plateaus without modifying the underlying quantum neural-network architecture~\cite{seo2026multivariate}. Compared with these approaches, the measurement normalization considered here operates directly on the expectation-value vector already produced at the output of a conventional variational quantum circuit (VQC). It leaves the quantum ansatz and gate sequence unchanged and requires no intermediate measurements, auxiliary tomography, or adaptive optimization. Unlike probability-based log-ratio post-processing, it also does not require estimating computational-basis probability distributions or applying logarithmic transformations, but only introduces a simple classical normalization of the measured expectation-value vector.

Motivated by these considerations, we introduce the measurement-normalized variational quantum circuit (MNVQC), which applies a simple classical normalization to the vector of quantum measurement outcomes before constructing the learning objective, without modifying the underlying quantum circuit ansatz. By removing the overall scale of the measurement vector, this post-processing step modifies the gradient-scaling behavior of the objective and can mitigate gradient suppression. To elucidate the underlying mechanism, we first analyze measurement normalization in a simplified Haar-random setting, where its effect on gradient variance can be derived analytically. We then examine whether the same qualitative behavior persists in the full MNVQC through numerical gradient-scaling experiments and evaluate its practical consequences in image-classification tasks, showing that measurement normalization suppresses system-size-dependent gradient decay and generally improves test accuracy relative to the corresponding unnormalized VQC, with the largest gains observed in the more challenging multi-class settings.

\section{Models and Measurement Normalization}

\subsection{Measurement Normalization}

The output of a VQC is obtained by measuring the expectation values of the Pauli-$Z$ operator on a selected subset of qubits. The number of measured qubits, $n_{\mathrm{meas}}$, is determined by the required output dimension of the VQC layer and may therefore be smaller than the total number of qubits in the circuit. For a set of measured qubits $\mathcal{Q}_{\mathrm{meas}}=\{q_1,\ldots,q_{n_{\mathrm{meas}}}\}$, the quantum measurement output is represented as $\mathbf{o}_{qc}=(\langle Z_{q_1}\rangle,\ldots,\langle Z_{q_{n_{\mathrm{meas}}}}\rangle)$, where $\langle Z_{q_i}\rangle$ denotes the Pauli-$Z$ expectation value measured on qubit $q_i$.

We consider three processing schemes for the measurement-output vector, denoted throughout this work as $L_2$, $L_\infty$, and None. The $L_2$ scheme applies Euclidean normalization, $\mathbf{o}=\mathbf{o}_{qc}/\|\mathbf{o}_{qc}\|_2$, where $\|\mathbf{o}_{qc}\|_2=(\sum_i o_{i,qc}^2)^{1/2}$. The $L_\infty$ scheme applies maximum-norm normalization, $\mathbf{o}=\mathbf{o}_{qc}/\|\mathbf{o}_{qc}\|_\infty$, where $\|\mathbf{o}_{qc}\|_\infty=\max_i |o_{i,qc}|$. The None scheme applies no normalization, such that $\mathbf{o}=\mathbf{o}_{qc}$.

In the measurement-normalized variational quantum circuit (MNVQC), one of these normalization schemes is applied to the vector of Pauli-$Z$ expectation values obtained at the output of the variational quantum circuit. The processed vector $\mathbf{o}$ is then used as the final model output for constructing the learning objective.

\subsection{Measurement-Normalized Variational Quantum Circuit}

\begin{figure*}
  \centering
  \includegraphics[width = 1\columnwidth]{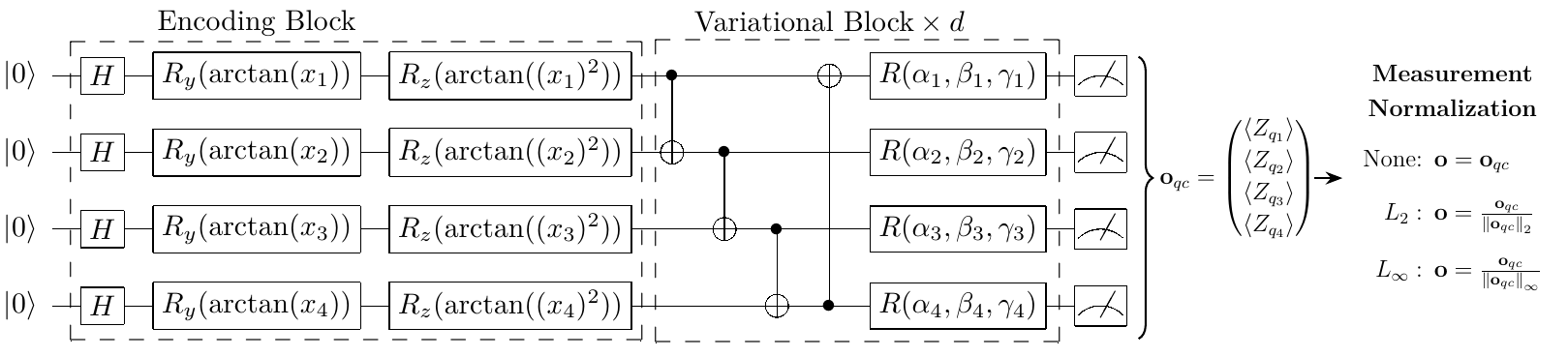}
  \caption{{\bfseries Measurement-normalized variational quantum circuit architecture.} The input vector is encoded into the quantum state by applying a Hadamard gate followed by $R_y(\arctan(x_i))$ and $R_z(\arctan(x_i^2))$  rotations to each qubit. The encoded state is subsequently processed by a variational block consisting of entangling CNOT gates and trainable single-qubit rotations $R(\alpha_i,\beta_i,\gamma_i)$. The variational block is repeated $d$ times, where $d$ denotes the circuit depth. Pauli-$Z$ expectation values are then measured on the selected qubits to form the quantum-circuit output $\mathbf{o}_{qc}=(\langle Z_{q_1}\rangle,\ldots,\langle Z_{q_{n_{\mathrm{meas}}}}\rangle)$. The measurement vector is either left unchanged (None) or normalized using the $L_2$ or $L_\infty$ norm to obtain the final output $\mathbf{o}$.}
  \label{Fig:MNVQC_Architecture}
\end{figure*}

Figure~\ref{Fig:MNVQC_Architecture} illustrates the architecture of the measurement-normalized variational quantum circuit (MNVQC). The underlying VQC architecture follows the circuit design introduced in Ref.~\cite{chen2021end}, consisting of an encoding block followed by a sequence of variational blocks and Pauli-Z measurements. We extend this architecture by applying measurement normalization to the classical measurement outputs before constructing the learning objective.

Given an input vector $\mathbf{x}=(x_1,\ldots,x_n)$, each component $x_i$ is encoded into the corresponding qubit. Starting from $\ket{0}$, a Hadamard gate is first applied, followed by the rotations $R_y(\arctan(x_i))$ and $R_z(\arctan(x_i^2))$. The arctangent transformation maps real-valued inputs to a bounded rotation-angle range.

The encoded quantum state is then processed by the variational block. As shown in Fig.~\ref{Fig:MNVQC_Architecture}, the qubits are entangled using controlled-NOT (CNOT) gates, followed by trainable single-qubit rotations $R(\alpha_i,\beta_i,\gamma_i)$, where $\alpha_i$, $\beta_i$, and $\gamma_i$ are variational parameters. The variational block is repeated $d$ times, where $d$ denotes the circuit depth in terms of the number of repeated variational blocks.

After the variational evolution, Pauli-$Z$ expectation values are measured on a selected set of qubits $\mathcal{Q}_{\mathrm{meas}}=\{q_1,\ldots,q_{n_{\mathrm{meas}}}\}$, producing the quantum-circuit output vector $\mathbf{o}_{qc}=(\langle Z_{q_1}\rangle,\ldots,\langle Z_{q_{n_{\mathrm{meas}}}}\rangle)$. The measurement vector is subsequently processed using one of the normalization schemes introduced above. For the unnormalized baseline (None), $\mathbf{o}=\mathbf{o}_{qc}$; for $L_2$ normalization, $\mathbf{o}=\mathbf{o}_{qc}/\|\mathbf{o}_{qc}\|_2$; and for $L_\infty$ normalization, $\mathbf{o}=\mathbf{o}_{qc}/\|\mathbf{o}_{qc}\|_\infty$. The resulting vector $\mathbf{o}$ serves as the final output of the MNVQC and is used to construct the learning objective.

\subsection{Random Parameterized Quantum Circuit}

To study the effect of measurement normalization on gradient scaling in a controlled setting, we consider a random parameterized quantum circuit (RPQC)~\cite{mcclean2018barren}. Unlike the MNVQC introduced above, the RPQC contains no data-encoding block and consists solely of repeated variational blocks.

\begin{figure}
  \centering
  \includegraphics[width=0.5\columnwidth]{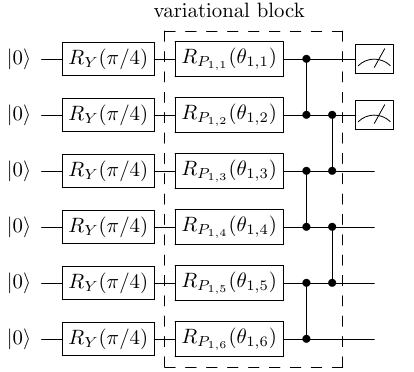}
  \caption{{\bfseries Random parameterized quantum circuit architecture.} Each qubit is initialized in $\ket{0}$ and first undergoes a fixed $R_y(\pi/4)$ rotation. Within each variational block (dashed box), the $i$th qubit is acted on by a parameterized rotation $R_{P_{j,i}}(\theta_{j,i})$, where $\theta_{j,i}\in[0,2\pi)$ and the rotation axis $P_{j,i}$ is randomly selected from $\{X,Y,Z\}$. Controlled-$Z$ gates are subsequently applied to entangle the qubits. The variational block is repeated $d$ times, and Pauli-$Z$ expectation values are measured on the first two qubits.}
  \label{Fig:RPQC_Architecture}
\end{figure}

As illustrated in Fig.~\ref{Fig:RPQC_Architecture}, all qubits are initialized in the state $\ket{0}$ and first undergo a fixed rotation $R_y(\pi/4)$. Within the $j$th variational block, the $i$th qubit is acted on by a parameterized single-qubit rotation $R_{P_{j,i}}(\theta_{j,i})$, where $\theta_{j,i}\in[0,2\pi)$ and the rotation axis $P_{j,i}$ is independently selected from $\{X,Y,Z\}$.

Following the single-qubit rotations, controlled-$Z$ gates are applied to entangle the qubits. The variational block is repeated $d$ times, where $d$ denotes the circuit depth used in the RPQC experiments. After the final variational block, Pauli-$Z$ expectation values are measured on the first two qubits, giving the measurement vector $\mathbf{o}_{qc}=(\langle Z_1\rangle,\langle Z_2\rangle)$. This RPQC provides the simplified circuit model used in the subsequent theoretical and numerical analyses of gradient scaling under measurement normalization.

\section{Results}

\subsection{MNVQC Classification Performance}

\begin{figure}
  \centering
  \includegraphics[width=0.95\columnwidth]{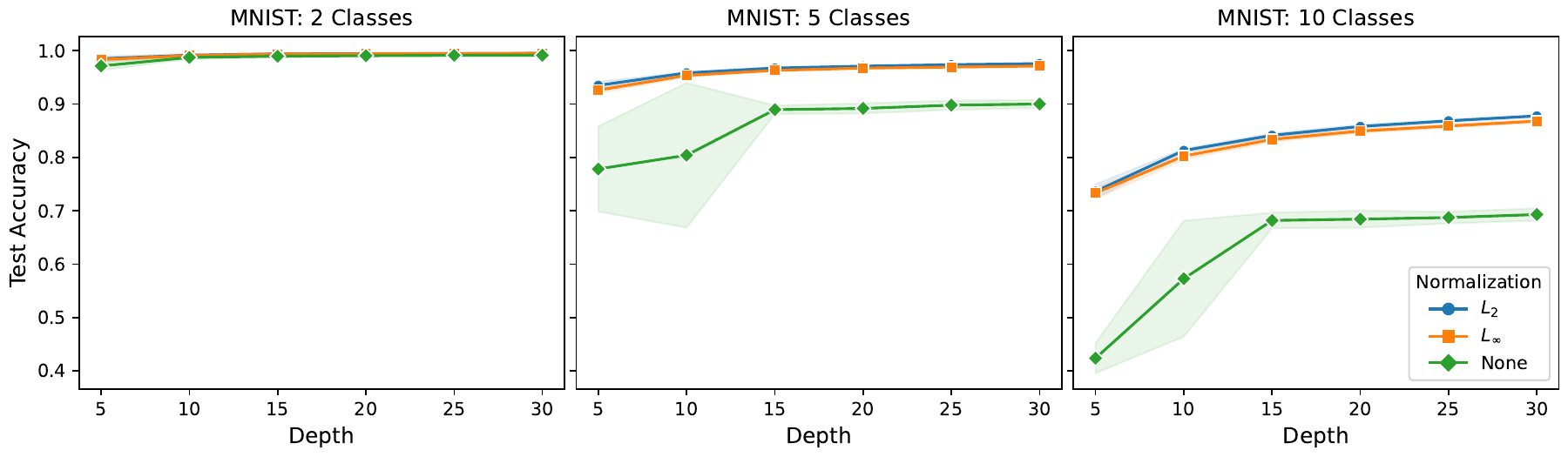}
  \caption{{\bfseries MNIST test accuracy of the MNVQC across circuit depths and numbers of classes.} Classification performance is shown for two-class (left), five-class (middle), and ten-class (right) MNIST tasks under $L_2$ normalization, $L_\infty$ normalization, and no normalization. The circuit depth $d$ denotes the number of repeated variational blocks. Shaded regions indicate one standard deviation across repeated experiments.}
  \label{Fig:MNVQC_MNIST_Acc}
\end{figure}

\begin{figure}
  \centering
  \includegraphics[width=0.95\columnwidth]{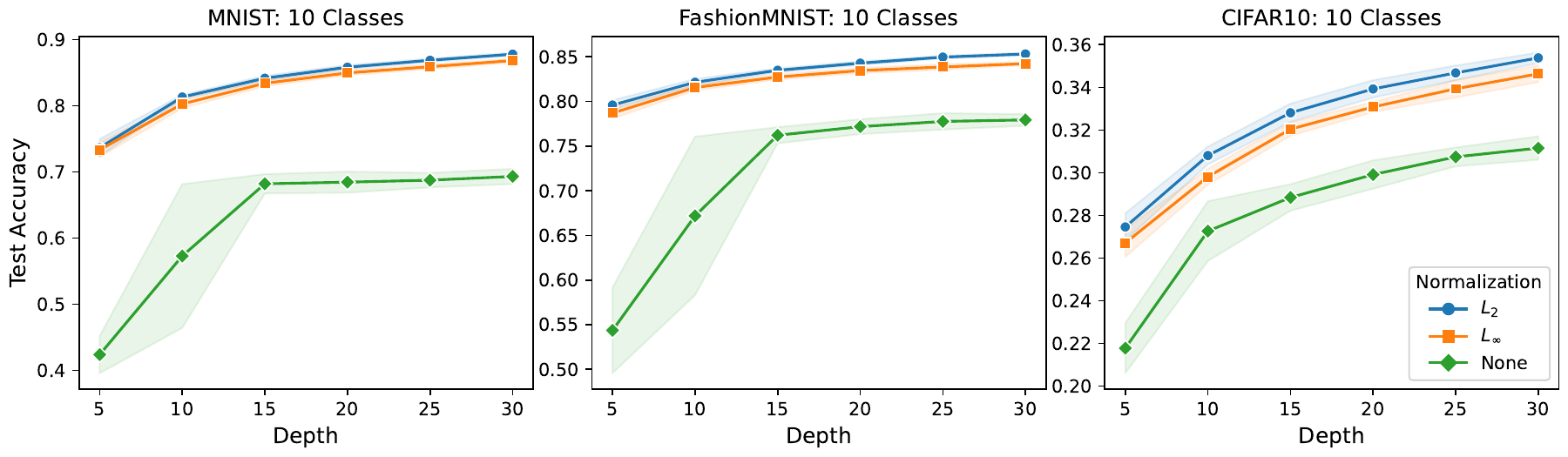}
  \caption{{\bfseries Ten-class MNVQC test accuracy across datasets and circuit depths.} Classification performance is compared on MNIST (left), Fashion-MNIST (middle), and CIFAR-10 (right), each using all ten classes. Results are shown for $L_2$ normalization, $L_\infty$ normalization, and no normalization as a function of circuit depth $d$. Shaded regions indicate one standard deviation across repeated experiments.}
  \label{Fig:MNVQC_10_Acc}
\end{figure}

Figures~\ref{Fig:MNVQC_MNIST_Acc} and~\ref{Fig:MNVQC_10_Acc} summarize the classification performance of the MNVQC on image-classification tasks. The $x$-axis denotes the circuit depth $d$, defined as the number of repeated variational blocks within the MNVQC, and the $y$-axis denotes the test accuracy. We compare three measurement-processing schemes: $L_2$ normalization, $L_\infty$ normalization, and no normalization (None). Shaded regions indicate one standard deviation across repeated experiments.

Figure~\ref{Fig:MNVQC_MNIST_Acc} compares MNVQC performance on MNIST classification with two, five, and ten classes. For the two-class task, all three schemes achieve similarly high accuracy, approaching $99\%$ as the circuit depth increases, indicating that normalization provides little additional benefit for this relatively simple task. The effect becomes more pronounced as the number of classes increases. For the five-class task, both $L_2$ and $L_\infty$ normalization achieve substantially higher accuracy than the unnormalized model across all evaluated depths. A similar but larger separation is observed for the ten-class task, where the normalized models consistently outperform the unnormalized model. Although increasing circuit depth improves the performance of all three schemes, normalization provides a substantial accuracy advantage, particularly for the more challenging multi-class settings. The $L_2$ and $L_\infty$ schemes exhibit comparable performance, with $L_2$ generally achieving slightly higher accuracy.

Figure~\ref{Fig:MNVQC_10_Acc} further compares the three normalization schemes across MNIST, Fashion-MNIST, and CIFAR-10, with all datasets using ten classes. For MNIST, both normalized models substantially outperform the unnormalized model, and their accuracy increases gradually with circuit depth. The same trend is observed for Fashion-MNIST, where $L_2$ and $L_\infty$ normalization maintain consistently higher accuracy than the unnormalized configuration across all depths. For CIFAR-10, overall accuracy is considerably lower than for MNIST and Fashion-MNIST, but normalization still provides a consistent improvement. In particular, $L_2$ normalization achieves the highest accuracy across the evaluated depths, followed closely by $L_\infty$ normalization, while the unnormalized model performs worst. Across all three ten-class datasets, increasing the circuit depth generally improves classification accuracy, while measurement normalization provides an additional and consistent performance gain.

\subsection{Gradient Scaling in MNVQCs}

\begin{figure}
  \centering
  \includegraphics[width = 0.95\columnwidth]{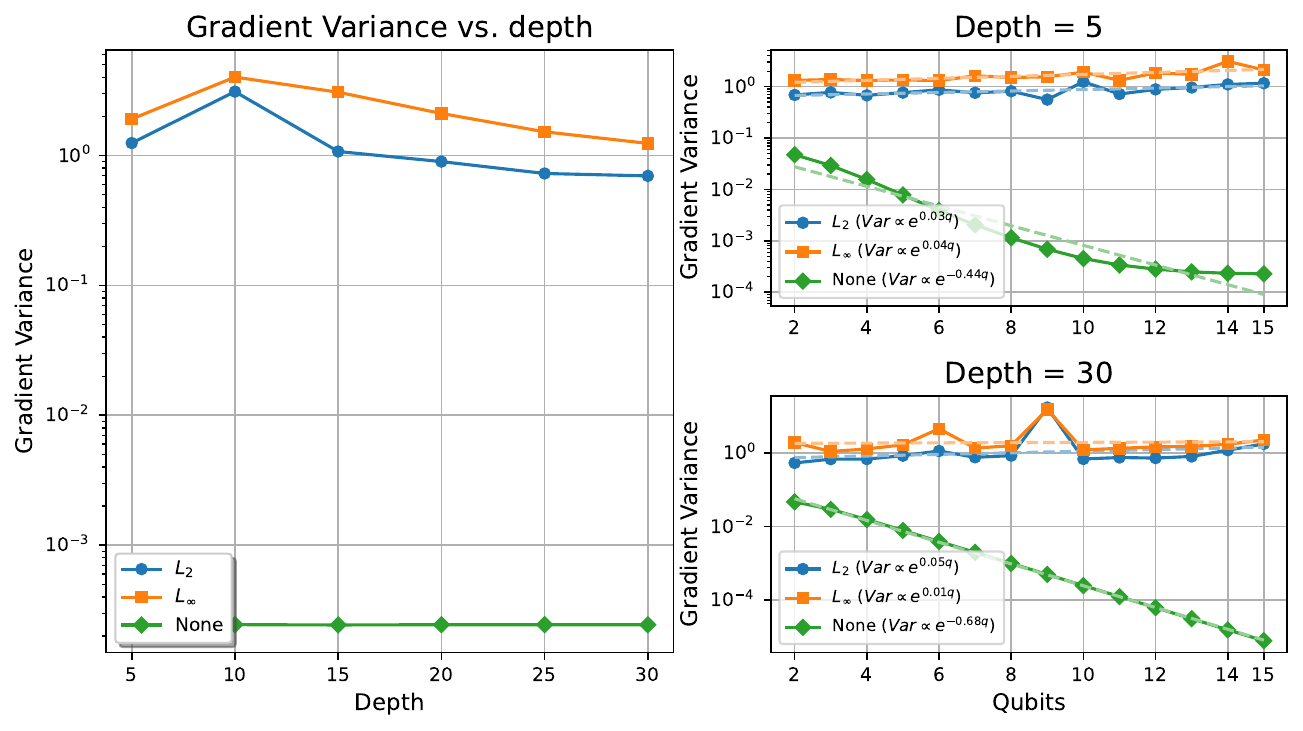}
  \caption{{\bfseries Gradient variance analysis in the MNVQC.} \textbf{(Left)} Dependence of gradient variance on the circuit depth $d$ for the MNVQC under $L_2$ normalization, $L_\infty$ normalization, and no normalization. \textbf{(Right)} Gradient variance as a function of the number of qubits for two representative circuit depths, $d=5$ (top) and $d=30$ (bottom). Dashed lines indicate exponential fits. The normalized schemes maintain large gradient variance as the number of qubits increases, whereas the unnormalized scheme exhibits clear exponential decay.}
  \label{Fig:MNVQC_Grad_Var_DL}
\end{figure}

To examine whether measurement normalization improves trainability in the full MNVQC, we compute the gradient variance of randomly initialized circuits using Pauli-$Z$ expectation-value outputs. Figure~\ref{Fig:MNVQC_Grad_Var_DL} summarizes two complementary views of the scaling behavior. The left panel shows the dependence of gradient variance on the circuit depth $d$, while the right panels show its dependence on the number of qubits for two representative depths, $d=5$ and $d=30$. We compare three measurement-processing schemes: $L_2$ normalization, $L_\infty$ normalization, and no normalization.

The left panel of Fig.~\ref{Fig:MNVQC_Grad_Var_DL} shows that the normalized models maintain large gradient variance across all examined circuit depths, whereas the unnormalized model remains several orders of magnitude smaller throughout. In particular, both $L_2$ and $L_\infty$ normalization yield gradient variances of order unity, while the unnormalized configuration stays near $10^{-4}$. Thus, applying normalization substantially suppresses gradient collapse in the MNVQC. Among the normalized schemes, $L_\infty$ generally exhibits the largest gradient variance, while $L_2$ remains slightly smaller but comparably stable.

The right panels of Fig.~\ref{Fig:MNVQC_Grad_Var_DL} show how gradient variance scales with the number of qubits. For both the shallow circuit ($d=5$) and the deeper circuit ($d=30$), the normalized schemes maintain gradient variances of order unity and do not exhibit clear exponential suppression as the number of qubits increases. In contrast, the unnormalized model shows a strong decrease in gradient variance with increasing system size. At $d=5$, the gradient variance initially decreases rapidly but gradually saturates at larger qubit numbers, approaching approximately $10^{-4}$ within the evaluated range. At $d=30$, however, the gradient variance continues to decrease throughout the examined range without exhibiting the same saturation behavior. Correspondingly, the fitted exponential decay becomes steeper, changing from approximately $\mathrm{Var}\propto e^{-0.44n_q}$ at $d=5$ to $\mathrm{Var}\propto e^{-0.68n_q}$ at $d=30$, where $n_q$ denotes the number of qubits. The larger magnitude of the decay coefficient at greater circuit depth indicates stronger system-size-dependent gradient suppression in deeper unnormalized MNVQCs.

Overall, Fig.~\ref{Fig:MNVQC_Grad_Var_DL} shows that measurement normalization maintains substantially larger gradient variance and prevents the strong system-size-dependent gradient suppression observed in the unnormalized MNVQC. Without normalization, the suppression becomes more pronounced at greater circuit depth, as reflected by the steeper exponential decay and the absence of saturation within the evaluated qubit range for $d=30$. These numerical results are consistent with the classification results in Figs.~\ref{Fig:MNVQC_MNIST_Acc} and~\ref{Fig:MNVQC_10_Acc}, where the normalized models achieve substantially higher test accuracy than the unnormalized model, particularly for more challenging classification tasks. Although $L_\infty$ normalization generally yields slightly larger gradient variance than $L_2$, their classification performance is comparable, indicating that maintaining sufficiently large gradients improves trainability but does not alone determine the final predictive performance. We further verify in Fig.~\ref{fig:supp_mnvqc_trimmed} of Appendix~\ref{app:robustness} that the same qualitative scaling persists after removing the 1\% largest-gradient samples, indicating that the observed mitigation is not driven solely by rare extreme-gradient events.

\subsection{Theoretical Gradient Scaling under Measurement Normalization}

To isolate how measurement normalization modifies gradient scaling, we consider the RPQC introduced above in a simplified Haar-random setting. We focus analytically on $L_2$ normalization and two Pauli-$Z$ expectation values, while the $L_\infty$ scheme is examined numerically. Let $U(\boldsymbol{\theta})$ denote the parameterized unitary acting on $n_q$ qubits, and define $E_i(\boldsymbol{\theta})=\langle 0|U^\dagger(\boldsymbol{\theta})Z_iU(\boldsymbol{\theta})|0\rangle$ for $i\in\{1,2\}$. We compare the unnormalized and $L_2$-normalized objectives,
\begin{equation}
  \mathcal{L}_0(\boldsymbol{\theta})=E_1-E_2,\qquad \mathcal{L}_N(\boldsymbol{\theta})=\frac{E_1-E_2}{\sqrt{E_1^2+E_2^2}}.
\end{equation}

For the unnormalized objective, $\partial_k\mathcal{L}_0=\partial_kE_1-\partial_kE_2$. Haar invariance gives $\mathbb{E}[\partial_k\mathcal{L}_0]=0$, while its variance satisfies
\begin{equation}
  \operatorname{Var}[\partial_k\mathcal{L}_0]=\mathbb{E}[(\partial_kE_1)^2]+\mathbb{E}[(\partial_kE_2)^2]-2\mathbb{E}[\partial_kE_1\partial_kE_2]=\Theta(2^{-n_q}).
\end{equation}
Thus, without normalization, the gradient variance decreases exponentially with the number of qubits, reproducing the characteristic barren-plateau scaling.

For the normalized objective, differentiation gives $\partial_k\mathcal{L}_N=(E_1+E_2)(E_2\partial_kE_1-E_1\partial_kE_2)/(E_1^2+E_2^2)^{3/2}$. Since the mean gradient again vanishes by Haar symmetry, the variance becomes
\begin{equation}
  \operatorname{Var}[\partial_k\mathcal{L}_N]=\mathbb{E}\!\left[\frac{(E_1+E_2)^2(E_1\partial_kE_2-E_2\partial_kE_1)^2}{(E_1^2+E_2^2)^3}\right].
\end{equation}

The scaling of this expression can be understood from Haar moments. Let $D=2^{n_q}$ denote the Hilbert-space dimension. For the traceless Pauli observables considered here, the relevant moments satisfy
\begin{equation}
  \mathbb{E}[E_i^2]=\Theta(D^{-1}),\qquad \mathbb{E}[E_i^4]=\Theta(D^{-2}),\qquad \mathbb{E}[E_i^6]=\Theta(D^{-3}),\qquad \mathbb{E}[(\partial_kE_i)^2]=\Theta(D^{-1}).
\end{equation}
Consequently, both the numerator and denominator entering the normalized gradient variance are governed by sixth-order Haar moments with characteristic scale $\Theta(D^{-3})$. Importantly, because they depend on the same Haar-random unitary, $\mathbb{E}[A/B]$ cannot in general be replaced by $\mathbb{E}[A]/\mathbb{E}[B]$. The full derivation in Appendix~\ref{app:theory} therefore controls the ratio directly using Haar-moment bounds together with concentration and anti-concentration arguments, yielding
\begin{equation}
  \operatorname{Var}[\partial_k\mathcal{L}_N]=\Theta(1).
\end{equation}
Thus, within the simplified Haar-random setting, $L_2$ measurement normalization removes the exponential suppression of gradient variance with increasing system size.

This analytical result isolates the gradient-rescaling mechanism introduced by measurement normalization, but it should not be interpreted as a general proof of barren-plateau avoidance for the complete MNVQC architecture. The full model contains additional data encoding, variational evolution, and measurement operations whose gradients introduce architectural dependencies not captured by the simplified Haar-random analysis. We therefore use numerical experiments to examine whether the same qualitative mitigation of gradient suppression persists in the practical circuit models.

\subsection{Numerical Analysis of RPQCs}

\begin{figure}
  \centering
  \includegraphics[width = 0.95\columnwidth]{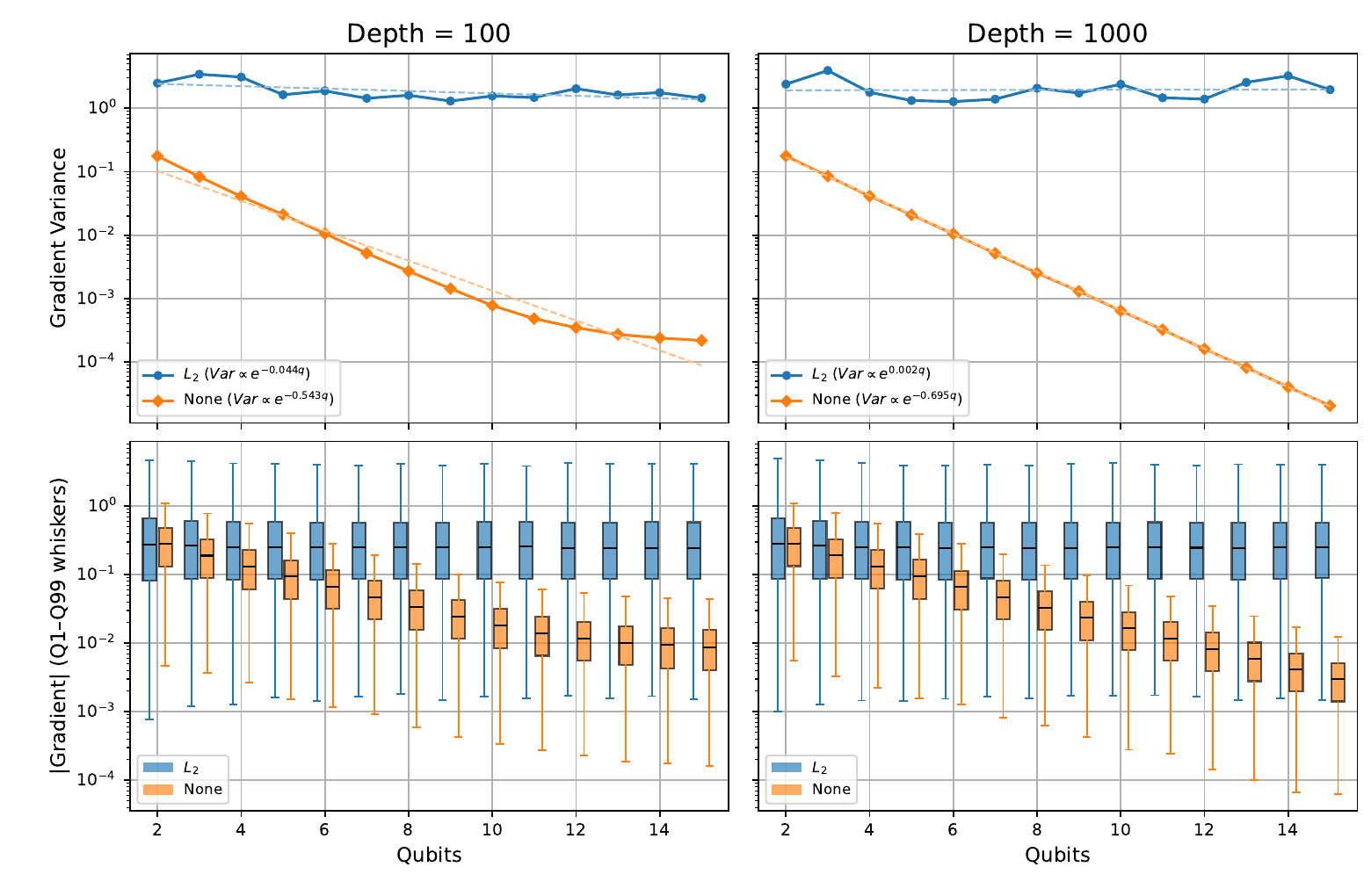}
  \caption{{\bfseries Gradient scaling in random parameterized quantum circuits.} Results are shown for RPQCs with circuit depths $d=100$ (left) and $d=1000$ (right). \textbf{(Top)} Gradient variance as a function of the number of qubits for the $L_2$-normalized and unnormalized objectives. Dashed lines indicate exponential fits. The unnormalized gradient variance decreases strongly with system size, whereas the $L_2$-normalized variance remains approximately constant. \textbf{(Bottom)} Distributions of absolute gradient magnitudes for the corresponding circuits. Boxes show the central gradient distribution and whiskers span the 1st to 99th percentiles; rare samples outside this range are omitted from the visualization for clarity, with the largest observed gradients being of order $10^2$. With $L_2$ normalization, the central gradient-magnitude distribution remains broadly stable as the number of qubits increases, whereas without normalization the distribution progressively shifts toward zero, with stronger suppression for the deeper circuit.}
  \label{Fig:RPQC}
\end{figure}

To isolate the effect of measurement normalization in a simpler setting, we next study the random parameterized quantum circuit (RPQC) introduced above. Unlike the MNVQC used for classification, the RPQC contains no data-encoding block and serves as a minimal model for examining how normalization influences gradient scaling. Figure~\ref{Fig:RPQC} presents both the gradient variance and the distribution of absolute gradient magnitudes as functions of the number of qubits for two representative circuit depths, $d=100$ and $d=1000$.

As shown in the upper panels of Fig.~\ref{Fig:RPQC}, the $L_2$-normalized objective maintains a gradient variance that is nearly independent of the number of qubits for both circuit depths. The fitted scaling is approximately $\mathrm{Var}\propto e^{-0.044n_q}$ for $d=100$ and $\mathrm{Var}\propto e^{0.002n_q}$ for $d=1000$, indicating that the gradient variance remains effectively constant as the system size increases. In contrast, the unnormalized objective exhibits strong system-size-dependent gradient suppression, with fitted trends $\mathrm{Var}\propto e^{-0.543n_q}$ for $d=100$ and $\mathrm{Var}\propto e^{-0.695n_q}$ for $d=1000$. This behavior is qualitatively consistent with the MNVQC results in Fig.~\ref{Fig:MNVQC_Grad_Var_DL}: at the shallower depth, the unnormalized gradient variance initially decreases with increasing system size but gradually saturates at larger qubit numbers, whereas at the greater depth it continues to decrease throughout the evaluated range. Accordingly, the larger magnitude of the decay coefficient at $d=1000$ indicates that increasing circuit depth strengthens the system-size-dependent gradient suppression in the unnormalized RPQC.

The lower panels of Fig.~\ref{Fig:RPQC} provide a complementary view of this behavior through the distributions of absolute gradient magnitudes. With $L_2$ normalization, the median and overall distribution of $|\partial_k\mathcal{L}|$ remain broadly stable as the number of qubits increases for both $d=100$ and $d=1000$. A small number of larger gradients occur outside the displayed 1st--99th percentile range, with the largest observed magnitudes being of order $10^2$. Without normalization, the entire gradient distribution progressively shifts toward smaller values as the system size increases. This shift is particularly pronounced for $d=1000$, where both the median and the upper range of the gradient magnitudes continue to decrease across the evaluated qubit numbers. To verify that the approximately size-independent variance under normalization is not driven by these rare large-gradient events, we additionally recompute the variance after removing the largest 1\% of absolute-gradient samples. As shown in Fig.~\ref{fig:supp_rpqc_trimmed} of Appendix~\ref{app:robustness}, the $L_2$-normalized variance remains approximately independent of system size after this removal, whereas the unnormalized variance retains its exponential decay. These results show that the observed scaling is not driven solely by rare extreme-gradient samples.

\begin{figure}
  \centering
  \includegraphics[width = 0.95\columnwidth]{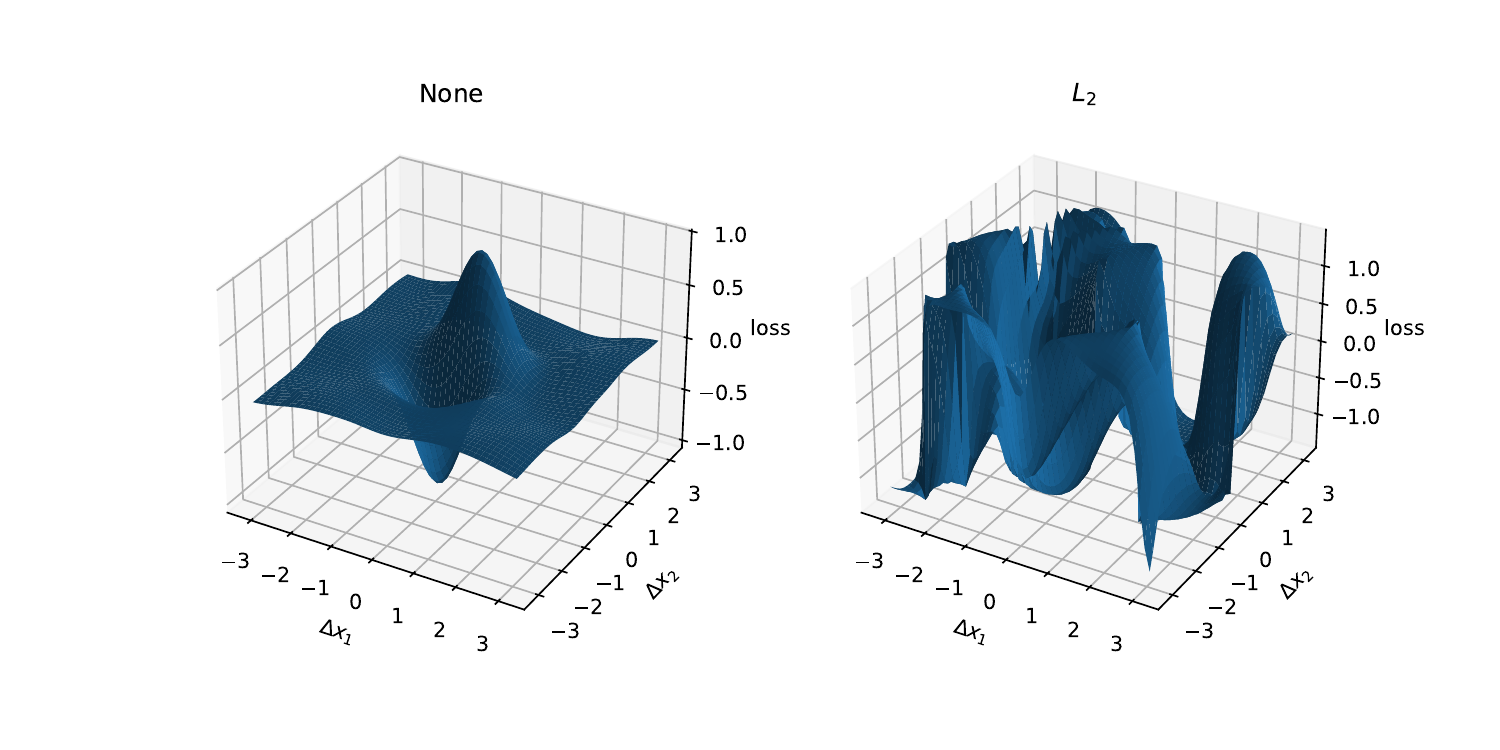}
  \caption{{\bfseries Loss landscapes of a random parameterized quantum circuit.} We compare the loss landscapes of an RPQC without normalization (left) and with $L_2$ normalization (right). The axes $\Delta x_1$ and $\Delta x_2$ represent the principal directions of parameter variation, derived via principal component analysis (PCA) on the gradient descent trajectory. The unnormalized landscape remains nearly flat across most of the parameter domain, with substantial variation confined to a localized central region. In contrast, the $L_2$-normalized landscape exhibits pronounced variations across a much broader region, producing clearly distinguishable peaks and valleys.}
  \label{Fig:RPQC_loss}
\end{figure}

Figure~\ref{Fig:RPQC_loss} provides a complementary visualization through the loss landscape. Without normalization, the loss surface is nearly flat across most of the parameter domain, and significant variation is confined to a small localized region near the center. This is the characteristic geometry associated with gradient suppression in a barren plateau. By contrast, the $L_2$-normalized landscape exhibits pronounced peaks, valleys, and extended variations across the parameter domain, indicating that informative gradients remain available over a substantially broader region of parameter space.

Taken together, Figs.~\ref{Fig:RPQC} and~\ref{Fig:RPQC_loss} provide numerical evidence that measurement normalization mitigates gradient suppression in RPQCs. The gradient-variance scaling shows that the unnormalized objective develops an increasingly severe dependence on system size, particularly at greater circuit depth, whereas $L_2$ normalization preserves an approximately size-independent variance. The gradient-magnitude distributions further show that this difference reflects a systematic shift of the unnormalized gradients toward zero, while normalized gradients remain broadly distributed. These observations are consistent with the theoretical gradient-scaling analysis presented above and support measurement normalization as the mechanism responsible for preserving trainable gradients in this simplified circuit setting.

\section{Discussion}

\subsection{Trainability and Classification Performance}

The results show that measurement normalization substantially improves the trainability of the MNVQC without modifying the underlying quantum circuit ansatz. Both $L_2$ and $L_\infty$ normalization maintain much larger gradient variance than the unnormalized configuration across the investigated circuit depths and system sizes. In contrast, the unnormalized gradient variance decreases strongly with increasing qubit number, with steeper decay at larger circuit depth, indicating that deeper circuits aggravate gradient suppression. The normalized models also consistently achieve higher classification accuracy on the more challenging five- and ten-class MNIST, Fashion-MNIST, and CIFAR-10 tasks, whereas normalization provides little additional benefit for the simpler two-class MNIST problem.

The relationship between gradient variance and classification accuracy is nevertheless not one-to-one. Although $L_\infty$ normalization generally yields slightly larger gradient variance than $L_2$ normalization, $L_2$ often achieves comparable or slightly better classification accuracy. Gradient variance should therefore be interpreted primarily as an indicator of trainability rather than as a direct predictor of final performance. Once sufficiently large gradients are preserved, other factors such as the geometry of the normalized objective, circuit expressivity, data representation, and optimization dynamics can also influence the final classification accuracy.

\subsection{Mechanism of Measurement Normalization}

The theoretical and numerical analyses provide a consistent explanation for the improved gradient scaling. In the simplified Haar-random setting, the unnormalized objective exhibits $\operatorname{Var}[\partial_k\mathcal{L}_0]=\Theta(2^{-n_q})$, whereas $L_2$ normalization yields $\operatorname{Var}[\partial_k\mathcal{L}_N]=\Theta(1)$. This result shows that normalization can compensate for the system-size dependence of the raw measurement scale and prevent the exponential suppression of gradient variance within the assumptions of the analytical model.

The RPQC experiments support the same mechanism numerically. The $L_2$-normalized gradient variance remains nearly independent of the number of qubits at both $d=100$ and $d=1000$, while the unnormalized variance decreases strongly with system size. The distributions of absolute gradient magnitudes further show that the unnormalized gradients systematically shift toward zero, and the corresponding loss landscape becomes nearly flat over much of the sampled parameter region. In contrast, normalization preserves broader gradient distributions and a more structured optimization landscape. Together with the MNVQC results, these observations suggest that measurement normalization consistently mitigates gradient suppression across both simplified random circuits and practical data-encoded VQCs.

\subsection{Limitations and Outlook}

The theoretical result should not be interpreted as a general proof of barren-plateau elimination in arbitrary VQCs. Our analysis is restricted to a Haar-random circuit with two Pauli-$Z$ expectation values and an $L_2$-normalized objective, whereas the practical MNVQC uses structured finite-depth circuits, data-dependent encoding, multiple outputs, and supervised learning; $L_\infty$ normalization is also examined only numerically. In addition, the present experiments are limited to noiseless simulation and a finite range of circuit sizes and depths. Future work should therefore extend the analysis to more realistic architectures and normalization schemes, investigate finite-shot and hardware-noise effects, and clarify the relationship between improved trainability, circuit expressivity, and classical simulability~\cite{Cerezo:2025yg}, since improved trainability alone does not establish computational quantum advantage.

\section{Methods}

\subsection{Datasets and Dimensional Reduction}

We evaluate the MNVQC on MNIST, Fashion-MNIST, and CIFAR-10. The MNIST experiments include two-class classification using digits $\{0,3\}$, five-class classification using $\{0,1,2,3,6\}$, and ten-class classification using all digits. Fashion-MNIST and CIFAR-10 are evaluated using all ten classes. For each task, all training and test images belonging to the selected classes are used. Each image is first flattened and reduced to ten dimensions using principal component analysis (PCA). PCA is fitted only on the training set and subsequently applied to the test set. The resulting features are then standardized using statistics computed from the training set only.

\subsection{MNVQC Experimental Setup}

All classification experiments use a ten-qubit MNVQC. The circuit depth $d$ is defined as the number of repeated variational blocks and is varied according to the values indicated in the corresponding figures. The number of measured Pauli-$Z$ expectation values is chosen to match the required output dimension of each classification task. The resulting measurement vector is processed using $L_2$ normalization, $L_\infty$ normalization, or no normalization, and the class corresponding to the largest output value is selected as the prediction. Models are trained using the Adam optimizer with a learning rate of $10^{-3}$, a batch size of 100, and cross-entropy loss for 25 epochs. Each configuration is repeated with 20 independent random seeds. All quantum simulations are performed using exact state-vector simulation with analytic expectation values ($\mathrm{shots=None}$).

\subsection{RPQC Experimental Setup}

The RPQC experiments use the circuit architecture described in Sec.~II. Circuit parameters are independently initialized from the Haar measure, and gradient statistics are estimated from $10^5$ random samples for each combination of system size and circuit depth. The numerical experiments focus on depths $d=100$ and $d=1000$. Pauli-$Z$ expectation values of the first two qubits are used to construct the unnormalized objective $\mathcal{L}_0$ and the $L_2$-normalized objective $\mathcal{L}_N$ defined in Sec.~III. Only $L_2$ normalization and the unnormalized case are compared in the RPQC experiments because these correspond directly to the two objectives considered in the theoretical analysis.

\subsection{Gradient-Variance and Loss-Landscape Analysis}

Gradient variance is evaluated using automatic differentiation over $10^5$ independently sampled random circuit configurations for each combination of qubit number and circuit depth. For Fig. 5, the objective is cross-entropy loss computed from two Pauli-Z expectation values after normalization, with target class 0. Inputs are sampled from a standard normal distribution, and single-qubit rotations are Haar-random initialized. Gradient variance is computed across independent samples for the first Euler angle of the first qubit in the first variational block. Exponential scaling with system size is obtained by fitting the logarithm of the gradient variance as a linear function of the number of qubits. For the loss-landscape analysis, we use a representative RPQC with 15 qubits and depth $d=1000$. The circuit is optimized using Adam, and the parameter vectors recorded along the optimization trajectory are projected onto their first two principal components using PCA. These two directions define $\Delta x_1$ and $\Delta x_2$. The loss is then evaluated over this two-dimensional parameter subspace while all remaining parameter-space directions are held fixed.

All reported gradient statistics are computed from the raw gradients without gradient clipping. The normalization is implemented directly as $\mathbf{o}=\mathbf{o}_{\mathrm{qc}}/\|\mathbf{o}_{\mathrm{qc}}\|_2$, without adding an $\epsilon$-stabilization term to the denominator. As a robustness check against rare large-gradient events, we additionally recompute the gradient variance after independently removing, for each qubit number and circuit depth, the 1\% of samples with the largest absolute gradient magnitudes.

\section{Acknowledgments}
This work was partially supported by National Science and Technology Council (NSTC) of Taiwan under Grant No.
113-2112-M-002-033-MY3, and  by grant NSF PHY-2309135 to the
Kavli Institute for Theoretical Physics (KITP). We also acknowledge the academic resources and advanced research infrastructure provided by the National Center for High-Performance Computing, National Institutes of Applied Research (NIAR), Taiwan.

\section{Contributions}
The project was conceived by S.C.T. and Y.J.K. S.C.T. and S.Y.C. proved the the scaling behavior of normalized loss function. S.C.T. performed the simulation under Y.J.K's supervision. All the authors wrote the manuscript.

\section{Data availability}
The source code and experimental results supporting the findings of this study are available in the GitHub repository at \url{https://github.com/CompQMNTU/Mitigating-Barren-Plateaus-with-Measurement-Normalization}.

\clearpage

\appendix

\section{Mitigation of Gradient Suppression through Measurement Normalization}
\label{app:theory}

Here we analyze how measurement normalization modifies gradient scaling in RPQCs. Specifically, we consider a normalized objective constructed from two Pauli-$Z$ expectation values and compare its gradient variance with that of the corresponding unnormalized objective. This simplified setting isolates the effect of measurement normalization used in the measurement-normalized variational quantum circuit (MNVQC) and allows its system-size scaling to be analyzed explicitly.

\subsection{Circuit setup and observables}

Initially, each qubit undergoes a rotation $R_Y(\pi/4)$ before entering the variational block. In the variational block, each gate applies a random rotation $R_{P_{i,j}}(\theta_{i,j})$, where $\theta_{i,j} \in [0, 2\pi)$ and $P_{i,j}$ is randomly chosen from the $X$, $Y$, and $Z$ axes. Next, controlled $Z$ gates are used to entangle the quantum states from each qubit. The variational block is repeated multiple times before measurement. Measurements are conducted on the first two qubits using the Pauli $Z$ operator, and their expectation values are calculated.

\subsection{Unnormalized loss: barren plateau, and normalized loss: main claim}

Define a unitary operator as
\begin{align}
  U(\vb{\theta}) = U(\theta_1,\dots,\theta_L),
\end{align}
where $\theta_1, \dots, \theta_L$ are the trainable parameters.
For Hermitian operators $Z_1$ and $Z_2$, we obtain the following expectations:
\begin{align}
  E_1(\theta) &= \mel{0}{U(\theta)^\dagger Z_1 U(\theta)}{0},\nonumber\\
  E_2(\theta) &= \mel{0}{U(\theta)^\dagger Z_2 U(\theta)}{0}.
\end{align}
Without loss of generality, let us define a loss function as the difference between two measurements,
\begin{align}
  L(\theta) = E_1(\theta) - E_2({\theta})
  = \mel{0}{U(\theta)^\dagger Z_1 U(\theta)}{0} - \mel{0}{U(\theta)^\dagger Z_2 U(\theta)}{0}.
\end{align}
The gradient of the loss function with respect to the parameter $\theta_k$ is given by
\begin{align}
  \partial_k L = \partial_k E_1 - \partial_k E_2 = \pdv{E_1}{\theta_k} - \pdv{E_2}{\theta_k}.
\end{align}
Since the parameters are sampled uniformly at random from the Haar measure, we can express the expected value of the gradient as
\begin{align}
  \mathbb{E}_{U \sim \text{Haar}}\qty[{\partial_k L}]
  = \int dU\, p(U)\,\partial_k L
  = \expval{\partial_k E_1} - \expval{\partial_k E_2} = 0.
\end{align}
The variance of the gradient is given by
\begin{align}
  \text{Var}\qty[\partial_k L]
  = \mathbb{E}_{U \sim \text{Haar}}\qty[(\partial_k L)^2]
  = \expval{(\partial_k E_1)^2} + \expval{(\partial_k E_2)^2}
    - \expval{2\partial_k E_1\partial_k E_2}
  \propto 2^{-n}.
\end{align}
Therefore, in the absence of normalization, $\text{Var}[\partial_k L] \propto 2^{-n}$, where $n$ is the number of qubits. The gradient variance decreases exponentially with the number of qubits, giving rise to the barren plateau phenomenon.

Now, consider the corresponding objective after applying $L_2$ normalization to the measurement-output vector $(E_1,E_2)$:
\begin{align}
  L_N(\theta) = \frac{E_1 - E_2}{\sqrt{E_1^2 + E_2^2}}.
\end{align}
The gradient of this normalized loss is
\begin{align}
  \partial_k L_N
  = -\frac{(E_1+E_2)(E_1\partial_k E_2 - E_2\partial_k E_1)}{\sqrt{E_1^2+E_2^2}^{\,3}}.
\end{align}
Its expected value vanishes,
\begin{align}
  \mathbb{E}_{U \sim \text{Haar}}\qty[\partial_k L_N]
  = \mathbb{E}_{U \sim \text{Haar}}\qty[
    -\frac{(E_1+E_2)(E_1\partial_k E_2-E_2\partial_k E_1)}{\sqrt{E_1^2+E_2^2}^{\,3}}]
  = 0,
\end{align}
where the zero mean follows from Haar invariance and odd symmetry of the integrand under sign-flip transformations of the measured observables (equivalently, under an involutive change of variables on the Haar ensemble).
The variance is given by
\begin{align}
  \label{eq:variance}
  \text{Var}\qty[\partial_k L_N]
  &= \mathbb{E}_{U \sim \text{Haar}}\qty[(\partial_k L_N)^2]
   = \mathbb{E}_{U \sim \text{Haar}}\qty[
       \frac{(E_1+E_2)^2(E_1\partial_k E_2-E_2\partial_k E_1)^2}{(E_1^2+E_2^2)^3}].
\end{align}
The main claim of the normalized analysis is that this variance remains order-one with system size,
\begin{align}
  \mathrm{Var}[\partial_k L_N] = \Theta(1),
\end{align}
with the next subsection providing the required Haar-moment and concentration ingredients.

\subsection{Moment bounds, anti-concentration, and proof of \texorpdfstring{$\Theta(1)$}{Theta(1)} gradient variance}

In the following, $\mathbb{E}[\cdot]$ and $\Pr(\cdot)$ denote expectation and probability with respect to $U \sim \mathrm{Haar}(\mathcal{U}(D))$, i.e., integration against the Haar measure on the unitary group, unless stated otherwise. The structured circuit $U(\theta)$ is treated as an approximate Haar-random unitary, valid when the ansatz forms a sufficiently high-order $t$-design; we use the Haar distribution as the exact distribution for the purposes of this analysis.

Throughout the scaling argument below, we make explicit a generic non-degeneracy condition on the relevant joint Haar moments: the parameter-shifted observables are not asymptotically perfectly correlated, symmetry does not enforce cancellation of all leading-order contributions to the numerator, and the small-denominator region does not acquire anomalously increasing weight with system size. These conditions exclude fine-tuned degeneracies rather than modifying the characteristic Haar scaling, and are consistent with the numerical gradient distributions and robustness tests reported below.

By the parameter-shift rule~\cite{mitarai2018quantum},
\begin{align}
  \partial_{k} E_1(\theta)
  &= \frac{1}{2} \qty( E_1\!\left(\theta_{k} + \tfrac{\pi}{2}\right)
     - E_1\!\left(\theta_{k} - \tfrac{\pi}{2}\right)),\nonumber\\
  \partial_{k} E_2(\theta)
  &= \frac{1}{2} \qty( E_2\!\left(\theta_{k} + \tfrac{\pi}{2}\right)
     - E_2\!\left(\theta_{k} - \tfrac{\pi}{2}\right)).
\end{align}
The numerator and denominator of Eq.~\eqref{eq:variance} expand as
\begin{align}
  (E_{1}+E_{2})^2
  &= E_{1}^2 + E_{2}^2 + 2 E_{1}E_{2},\\
  (E_{1} \partial_{k} E_{2} - E_{2}\partial_k E_{1})
  &= \frac{E_{1}}{2}\!\left(E_2\!\left(\theta_{k}+\tfrac{\pi}{2}\right)
     - E_2\!\left(\theta_{k}-\tfrac{\pi}{2}\right)\right)
     - \frac{E_{2}}{2}\!\left(E_1\!\left(\theta_{k}+\tfrac{\pi}{2}\right)
     - E_1\!\left(\theta_{k}-\tfrac{\pi}{2}\right)\right),\\
  (E_{1}^2+E_{2}^2)^3
  &= E_{1}^6 + 3 E_{1}^4 E_{2}^2 + 3 E_{1}^2 E_{2}^4 + E_{2}^6.
\end{align}
Both numerator and denominator are therefore degree-six polynomials in the $E_i$ and their parameter-shifted variants, consistent with the sixth-order Haar moment scaling established below.

Let $D = 2^n$, and let $O = Z_a$ be any Pauli-$Z$ observable used in the measurements. Then
\begin{align}
  \mathrm{Tr}[O] = 0,\quad
  \mathrm{Tr}[O^2] = D,\quad
  \mathrm{Tr}[O^3] = 0,\quad
  \mathrm{Tr}[O^4] = D,\quad
  \mathrm{Tr}[O^6] = D.
\end{align}

\paragraph{Second and fourth moments of $E_i$.}
Using the $k=2$ Haar moment formula (derived in Sec.~\ref{sec:k2}) with $\mathrm{Tr}[O]=0$ and $\mathrm{Tr}[O^2]=D$:
\begin{align}
  \mathbb{E}[E_i^2]
  = \frac{\mathrm{Tr}[O^2]}{D(D+1)}
  = \frac{1}{D+1}
  = \Theta(D^{-1}).
  \label{eq:sec4c_e2}
\end{align}
Using the $k=4$ formula (Sec.~\ref{sec:k4}) with the same substitutions, the only surviving terms involve even powers of $O$:
\begin{align}
  \mathbb{E}[E_i^4]
  &= \frac{(D-1)!}{(D+3)!}\qty[3\,\mathrm{Tr}[O^2]^2 + 6\,\mathrm{Tr}[O^4]]
   = \frac{3D^2 + 6D}{(D+3)(D+2)(D+1)D}
   = \Theta(D^{-2}).
  \label{eq:sec4c_e4}
\end{align}

\paragraph{Second moment of the gradient.}
Since the Haar measure is invariant under left-multiplication by any fixed unitary, shifting $\theta_k$ by $\pm\pi/2$ maps the Haar ensemble to itself; hence $E_i^{\pm} \equiv E_i(\theta_k \pm \pi/2)$ are identically distributed to $E_i$. Using the parameter-shift rule,
\begin{align}
  \mathbb{E}[(\partial_k E_i)^2]
  &= \frac{1}{4}\mathbb{E}[(E_i^+ - E_i^-)^2]
   = \frac{1}{4}\qty(2\mathbb{E}[E_i^2] - 2\mathbb{E}[E_i^+ E_i^-]).
  \label{eq:sec4c_grad2_expand}
\end{align}
The cross-term $\mathbb{E}[E_i^+ E_i^-]$ is a joint second-order moment of two observables evaluated at different parameter values under the same Haar-random unitary and therefore has the same characteristic $D^{-1}$ scale. Under the non-degeneracy condition stated above, the shifted evaluations are not asymptotically perfectly correlated, so their leading-order difference does not vanish. Consequently,
\begin{align}
  \mathbb{E}[(\partial_k E_i)^2] = \Theta(D^{-1}).
  \label{eq:sec4c_grad2}
\end{align}

\paragraph{Joint moments of two observables.}
For two Hermitian observables $O_1, O_2$ acting on different qubits and a Haar-random unitary $U$, define $F_i = \mel{0}{U^\dagger O_i U}{0}$. The mixed moments satisfy
\begin{align}
  \mathbb{E}\qty[F_1^a F_2^b]
  = \frac{1}{\binom{a+b+D-1}{a+b}}
    \mathrm{Tr}\qty[\left(O_1^{\otimes a} \otimes O_2^{\otimes b}\right)
    P_{\mathrm{sym}}^{(D,\,a+b)}].
  \label{eq:sec4c_joint_moment}
\end{align}
This follows from the same Schur--Weyl duality argument as the single-observable formula in Sec.~\ref{sec:moments}, applied to the mixed tensor $O_1^{\otimes a}\otimes O_2^{\otimes b}$ in place of $O^{\otimes k}$; see~\cite{mele2024introduction} for the general framework.

For $O_1 = Z\otimes I$ and $O_2 = I\otimes Z$ acting on different qubits, the permutation expansion in Eq.~\eqref{eq:sec4c_joint_moment} can be organized according to the cycle structure of $\pi\in S_{a+b}$. Tracelessness eliminates terms containing isolated odd powers, while the surviving cycle traces are products of Pauli operators whose magnitudes scale at most linearly with $D$. Evaluating the low-order mixed moments required below gives
\begin{align}
  \mathbb{E}[F_1^2 F_2^2] = \Theta(D^{-2}),
\end{align}
and, more generally, the relevant even-order mixed contributions entering the sixth-order expansion have the characteristic scaling $\Theta(D^{-(a+b)/2})$ whenever their leading coefficient is nonzero. Odd-parity contributions vanish by the tracelessness and symmetry of the Pauli observables. The same joint-moment scaling applies to the second-order parameter-shift cross terms used in Eq.~\eqref{eq:sec4c_grad2_expand}.

\paragraph{Scaling of numerator and denominator.}
Define
\begin{align}
  A := (E_1+E_2)^2(E_1\partial_k E_2 - E_2\partial_k E_1)^2,\qquad
  B := (E_1^2+E_2^2)^3,
\end{align}
so that Eq.~\eqref{eq:variance} reads $\mathrm{Var}[\partial_k L_N] = \mathbb{E}[A/B]$.

For the denominator, substituting $\mathrm{Tr}[O]=0$, $\mathrm{Tr}[O^2]=D$, $\mathrm{Tr}[O^4]=D$, $\mathrm{Tr}[O^6]=D$ into the $k=6$ formula (Sec.~\ref{sec:k6}), the leading surviving term is $15\,\mathrm{Tr}[O^2]^3 = 15D^3$, giving
\begin{align}
  \mathbb{E}[E_i^6]
  = \frac{(D-1)!}{(D+5)!}\cdot 15D^3 + \cdots
  = \Theta(D^{-3}).
  \label{eq:sec4c_e6}
\end{align}
Hence $\mathbb{E}[B] = \Theta(D^{-3})$.

For the numerator, using the parameter-shift rule we write
\begin{align}
  A = \frac{1}{4}(E_1+E_2)^2
      \bigl(E_1(E_2^+ - E_2^-) - E_2(E_1^+ - E_1^-)\bigr)^2.
\end{align}
Every contribution in the expansion of $A$ is governed by joint sixth-order Haar moments: degree 2 arises from $(E_1+E_2)^2$ and degree 4 from the squared parameter-shift term. Equation~\eqref{eq:sec4c_joint_moment} therefore gives the characteristic sixth-order scale $D^{-3}$. Because individual mixed contributions may enter with different signs, their scaling alone does not exclude an exact cancellation of the leading coefficient. Under the generic non-degeneracy condition stated above, no symmetry enforces such a cancellation, and the combined leading-order coefficient remains nonzero. Hence
\begin{align}
  \mathbb{E}[A] = \Theta(D^{-3}).
\end{align}

\paragraph{Controlling $\mathbb{E}[A/B]$ via concentration and anti-concentration.}
We do not use the heuristic replacement $\mathbb{E}[A/B] \approx \mathbb{E}[A]/\mathbb{E}[B]$: since $A$ and $B$ both depend on the same Haar-random $U$, they are correlated, and fluctuations of $B$ near zero can strongly distort the ratio. Instead we control $A/B$ directly by splitting the domain into a typical set and its complement.

Define first the denominator-typical set
\begin{align}
  \Omega_D = \qty{c_1 D^{-1} \le E_1^2+E_2^2 \le c_2 D^{-1},
               \quad |E_i|, |\partial_k E_i| \le c_3 D^{-1/2}}.
\end{align}
The upper-tail bounds $\{E_1^2+E_2^2 > c_2 D^{-1}\}$ and $\{|\partial_k E_i| > c_3 D^{-1/2}\}$ follow from Levy's lemma (Sec.~\ref{sec:lipschitz}), since the relevant observables are Lipschitz. For the lower tail, applying the Paley--Zygmund inequality to $X=E_1^2+E_2^2$ gives
\begin{align}
  \Pr\qty[X>\vartheta\,\mathbb{E}[X]]
  \ge (1-\vartheta)^2\frac{\mathbb{E}[X]^2}{\mathbb{E}[X^2]},
\end{align}
with
\begin{align}
  \mathbb{E}[X]=\Theta(D^{-1}),\qquad \mathbb{E}[X^2]=\Theta(D^{-2}),
\end{align}
and therefore
\begin{align}
  \Pr\qty(X>\tfrac{1}{2}\mathbb{E}[X])=\Theta(1).
\end{align}
Thus the normalization denominator retains its natural scale $E_1^2+E_2^2=\Theta(D^{-1})$ on a set of $D$-independent probability. For the lower bound on the full ratio, we further restrict to the non-degenerate subset $\Omega\subset\Omega_D$ on which $|E_1+E_2|=\Theta(D^{-1/2})$ and $|E_1\partial_kE_2-E_2\partial_kE_1|=\Theta(D^{-1})$. Under the regularity condition stated above, $\Pr(\Omega)=\Theta(1)$. On this subset,
\begin{align}
  A=\Theta(D^{-3}),\qquad B=\Theta(D^{-3}),
\end{align}
and hence
\begin{align}
  0<c_-\le\frac{A}{B}\le c_+<\infty.
\end{align}

Accordingly, split
\begin{align}
  \mathbb{E}\qty[\frac{A}{B}]
  = \mathbb{E}\qty[\frac{A}{B}\,\mathbf{1}_{\Omega}]
  + \mathbb{E}\qty[\frac{A}{B}\,\mathbf{1}_{\Omega^c}].
\end{align}
The first term gives the lower bound $c_-\Pr(\Omega) = \Theta(1)$.

For the upper bound, apply the Cauchy--Schwarz inequality
$(E_1\partial_k E_2 - E_2\partial_k E_1)^2 \le (E_1^2+E_2^2)(\partial_k E_1^2+\partial_k E_2^2)$
together with $(E_1+E_2)^2 \le 2(E_1^2+E_2^2)$, giving
\begin{align}
  \frac{A}{B} \le \frac{2(\partial_k E_1^2+\partial_k E_2^2)}{E_1^2+E_2^2},
\end{align}
and hence
\begin{align}
  \mathbb{E}\qty[\frac{A}{B}]
  \le 2\,\mathbb{E}\qty[\frac{\partial_k E_1^2+\partial_k E_2^2}{E_1^2+E_2^2}].
\end{align}
Splitting this expectation into the denominator-typical region and its complement, the contribution from the typical region is $O(1)$ because both the numerator gradients and the denominator remain at their natural Haar scales. The upper-tail region has exponentially small probability by Levy concentration and therefore gives a negligible contribution. The remaining small-denominator region requires an anti-concentration assumption beyond positive Haar moments alone; under the regularity condition stated above, its contribution does not grow with $D$. This assumption excludes an anomalously singular accumulation of probability near $E_1=E_2=0$ and is consistent with the numerical robustness analysis in Sec.~II, where removing the largest-gradient tail does not alter the observed system-size scaling.

Combining this $O(1)$ upper bound with the constant-probability lower bound on the non-degenerate subset $\Omega$, we obtain
\begin{align}
  \mathrm{Var}[\partial_k L_N]
  = \mathbb{E}\qty[\frac{A}{B}]
  = \Theta(1).
\end{align}
Thus, under the stated Haar-random and non-degeneracy conditions, $L_2$ normalization removes the exponential system-size suppression of the gradient variance in this simplified model.

\subsection{Lipschitz concentration via Levy's lemma and Haar moment formulas}
\label{sec:lipschitz}

Consider $f(\psi) = \bra{\psi}O\ket{\psi}^k$. We establish its Lipschitz constant using Levy's Lemma~\cite{ledoux2001concentration,mele2024introduction}:
\begin{align}
  |f(u) - f(v)|
  &= \abs{\bra{u}O\ket{u}^k - \bra{v}O\ket{v}^k} \nonumber\\
  &= \abs{\sum_{j=0}^{k-1} \bra{u}O\ket{u}^{k-1-j}\bra{v}O\ket{v}^{j}}
     \cdot \abs{\bra{u}O\ket{u} - \bra{v}O\ket{v}} \nonumber\\
  &\le \abs{\sum_{j=0}^{k-1} \bra{u}O\ket{u}^{k-1-j}\bra{v}O\ket{v}^{j}}
     \cdot 2\|O\|\,\|u-v\| \nonumber\\
  &\le \left(\sum_{j=0}^{k-1}\|O\|^{k-1}\right) \cdot 2\|O\|\,\|u-v\| \nonumber\\
  &= 2k\|O\|^{k}\|u-v\|.
\end{align}
Hence $f(\psi) = \bra{\psi}O\ket{\psi}^k$ is Lipschitz with constant $2k\|O\|^k$, so by Levy's lemma it concentrates around its mean as $D = 2^n$ grows. In this proof, we use this concentration only for tail bounds and do not apply any ratio-of-expectations replacement.

To compute the Haar averages $\mathbb{E}_{\ket{\psi}\sim\mathrm{Haar}}[\bra{\psi}O\ket{\psi}^k]$, define the permutation matrix $V_D(\pi)$ for $\pi \in S_k$ by
\begin{align}
  V_D(\pi)\ket{\psi_1}\otimes\cdots\otimes\ket{\psi_k}
  = \ket{\psi_{\pi^{-1}(1)}}\otimes\cdots\otimes\ket{\psi_{\pi^{-1}(k)}},
  \label{def:permutation}
\end{align}
for all $\ket{\psi_1},\dots,\ket{\psi_k}\in\mathbb{C}^D$, equivalently
\begin{align}
  \label{eqn:permutation_matrtx_V_definition}
  V_D(\pi)
  = \sum_{i_1,\ldots,i_k\in[D]^k}
    \ketbra{i_{\pi^{-1}(1)},\ldots,i_{\pi^{-1}(k)}}{i_1,\cdots,i_k}
  = \sum_{i_1}^{D}\cdots\sum_{i_k}^{D}
    \ket{i_{\pi^{-1}(1)}}\otimes\cdots\otimes\ket{i_{\pi^{-1}(k)}}
    \bra{i_1}\otimes\cdots\otimes\bra{i_k}.
\end{align}
Then,
\begin{align}
  \mathbb{E}_{\ket{\psi}\sim\mathrm{Haar}}\bra{\psi}O\ket{\psi}^k
  = \frac{1}{\binom{k+D-1}{k}}\mathrm{Tr}\!\left[O^{\otimes k}P_{\mathrm{sym}}^{(D,k)}\right],
  \label{eq:haar_moment_general}
\end{align}
where $P_{\mathrm{sym}}^{(D,k)} = \frac{1}{k!}\sum_{\pi\in S_k}V_D(\pi)$.
\label{sec:moments}

\subsection{Case: \texorpdfstring{$k=2$}{k=2}}
\label{sec:k2}

The $k=2$ symmetrized projector is $P_{\mathrm{sym}}^{(D,2)} = \tfrac{1}{2}(I + \mathrm{SWAP})$, giving
\begin{align}
  \mathbb{E}_{\ket{\psi}\sim\mathrm{Haar}}\bra{\psi}O\ket{\psi}^2
  = \frac{\mathrm{Tr}[O^2] + (\mathrm{Tr}[O])^2}{D(D+1)}.
\end{align}
For $O = Z_a$ with $\mathrm{Tr}[O] = 0$ and $\mathrm{Tr}[O^2] = D$,
\begin{align}
  \mathbb{E}[E_i^2]
  = \frac{D}{D(D+1)}
  = \frac{1}{D+1}
  = \Theta(D^{-1}),
\end{align}
confirming Eq.~\eqref{eq:sec4c_e2}.

\subsection{Case: \texorpdfstring{$k=3$}{k=3}}

\begin{align}
  \mathbb{E}_{\ket{\psi}\sim\mathrm{Haar}}\bra{\psi}O\ket{\psi}^3
  = \frac{1}{\binom{D+2}{3}}\mathrm{Tr}\!\left[O^{\otimes 3}P_{\mathrm{sym}}^{(D,3)}\right].
\end{align}
Based on Eq.~\eqref{eqn:permutation_matrtx_V_definition}, we enumerate all $\pi\in S_3$:
\begin{itemize}
  \item $\pi_0 = e = (1)(2)(3)$ (identity)
  \item $\pi_1 = (12)$ (swap 1 and 2)
  \item $\pi_2 = (13)$ (swap 1 and 3)
  \item $\pi_3 = (23)$ (swap 2 and 3)
  \item $\pi_4 = (123)$ (cyclic: $1\to2\to3\to1$)
  \item $\pi_5 = (132)$ (cyclic: $1\to3\to2\to1$)
\end{itemize}
with permutation matrices
\begin{itemize}
  \item $V_D(\pi_0) = \sum_{i_1,i_2,i_3}^D \ket{i_1}\!\otimes\!\ket{i_2}\!\otimes\!\ket{i_3}\bra{i_1}\!\otimes\!\bra{i_2}\!\otimes\!\bra{i_3}$
  \item $V_D(\pi_1) = \sum_{i_1,i_2,i_3}^D \ket{i_1}\!\otimes\!\ket{i_2}\!\otimes\!\ket{i_3}\bra{i_2}\!\otimes\!\bra{i_1}\!\otimes\!\bra{i_3}$
  \item $V_D(\pi_2) = \sum_{i_1,i_2,i_3}^D \ket{i_1}\!\otimes\!\ket{i_2}\!\otimes\!\ket{i_3}\bra{i_3}\!\otimes\!\bra{i_2}\!\otimes\!\bra{i_1}$
  \item $V_D(\pi_3) = \sum_{i_1,i_2,i_3}^D \ket{i_1}\!\otimes\!\ket{i_2}\!\otimes\!\ket{i_3}\bra{i_1}\!\otimes\!\bra{i_3}\!\otimes\!\bra{i_2}$
  \item $V_D(\pi_4) = \sum_{i_1,i_2,i_3}^D \ket{i_1}\!\otimes\!\ket{i_2}\!\otimes\!\ket{i_3}\bra{i_3}\!\otimes\!\bra{i_1}\!\otimes\!\bra{i_2}$
  \item $V_D(\pi_5) = \sum_{i_1,i_2,i_3}^D \ket{i_1}\!\otimes\!\ket{i_2}\!\otimes\!\ket{i_3}\bra{i_2}\!\otimes\!\bra{i_3}\!\otimes\!\bra{i_1}$
\end{itemize}

Computing each trace term:
\begin{align}
  \mathrm{Tr}[O^{\otimes 3}V_D(\pi_0)]
  &= (\mathrm{Tr}[O])^3,\\
  \mathrm{Tr}[O^{\otimes 3}V_D(\pi_1)]
  &= \mathrm{Tr}[O^2]\,\mathrm{Tr}[O],\\
  \mathrm{Tr}[O^{\otimes 3}V_D(\pi_2)]
  &= \mathrm{Tr}[O^2]\,\mathrm{Tr}[O],\\
  \mathrm{Tr}[O^{\otimes 3}V_D(\pi_3)]
  &= \mathrm{Tr}[O^2]\,\mathrm{Tr}[O],\\
  \mathrm{Tr}[O^{\otimes 3}V_D(\pi_4)]
  &= \mathrm{Tr}[O^3],\\
  \mathrm{Tr}[O^{\otimes 3}V_D(\pi_5)]
  &= \mathrm{Tr}[O^3].
\end{align}
Summing (coefficients equal conjugacy class sizes in $S_3$):
\begin{align}
  \mathbb{E}_{\ket{\psi}\sim\mathrm{Haar}}\bra{\psi}O\ket{\psi}^3
  = \frac{(\mathrm{Tr}[O])^3 + 3\,\mathrm{Tr}[O^2]\,\mathrm{Tr}[O] + 2\,\mathrm{Tr}[O^3]}
         {(D+2)(D+1)D}.
\end{align}

\subsection{Case: \texorpdfstring{$k=4$}{k=4}}
\label{sec:k4}

\begin{align}
  \mathbb{E}_{\ket{\psi}\sim\mathrm{Haar}}\bra{\psi}O\ket{\psi}^4
  = \frac{1}{\binom{D+3}{4}}\mathrm{Tr}\!\left[O^{\otimes 4}P_{\mathrm{sym}}^{(D,4)}\right].
\end{align}
The conjugacy classes of $S_4$ are listed in Table~\ref{tabS4}~\cite{SGS4}.

\begin{table}[!ht]
  \centering
  \begin{tabular}{|c|c|c|c|}
    \hline
    \textbf{Partition} & \textbf{Cycle type} & \textbf{Representative} & \textbf{Class size} \\ \hline
    $1+1+1+1$ & Identity            & $()$           & $1$  \\ \hline
    $2+1+1$   & One transposition   & $(1\ 2)$       & $6$  \\ \hline
    $2+2$     & Two transpositions  & $(1\ 2)(3\ 4)$ & $3$  \\ \hline
    $3+1$     & One 3-cycle         & $(1\ 2\ 3)$    & $8$  \\ \hline
    $4$       & One 4-cycle         & $(1\ 2\ 3\ 4)$ & $6$  \\ \hline
  \end{tabular}
  \caption{\label{tabS4}Conjugacy classes in $S_4$.}
\end{table}

\begin{align}
  \mathbb{E}_{\ket{\psi}\sim\mathrm{Haar}}\bra{\psi}O\ket{\psi}^4
  = \frac{(D-1)!}{(D+3)!}
    \qty[(\mathrm{Tr}[O])^4 + 6(\mathrm{Tr}[O])^2\mathrm{Tr}[O^2]
         + 3(\mathrm{Tr}[O^2])^2 + 8\,\mathrm{Tr}[O]\,\mathrm{Tr}[O^3]
         + 6\,\mathrm{Tr}[O^4]].
\end{align}

\subsection{Case: \texorpdfstring{$k=5$}{k=5}}

\begin{align}
  \mathbb{E}_{\ket{\psi}\sim\mathrm{Haar}}\bra{\psi}O\ket{\psi}^5
  = \frac{1}{\binom{D+4}{5}}\mathrm{Tr}\!\left[O^{\otimes 5}P_{\mathrm{sym}}^{(D,5)}\right].
\end{align}
The conjugacy classes of $S_5$ are listed in Table~\ref{tabS5}~\cite{SGS5}.

\begin{table}[!ht]
  \centering
  \begin{tabular}{|c|c|c|c|}
    \hline
    \textbf{Partition} & \textbf{Cycle type} & \textbf{Representative} & \textbf{Class size} \\ \hline
    $1+1+1+1+1$ & Identity                        & $()$                & $1$  \\ \hline
    $2+1+1+1$   & One transposition               & $(1\ 2)$            & $10$ \\ \hline
    $2+2+1$     & Two transpositions              & $(1\ 2)(3\ 4)$      & $15$ \\ \hline
    $3+1+1$     & One 3-cycle                     & $(1\ 2\ 3)$         & $20$ \\ \hline
    $3+2$       & One 3-cycle, one transposition  & $(1\ 2\ 3)(4\ 5)$   & $20$ \\ \hline
    $4+1$       & One 4-cycle                     & $(1\ 2\ 3\ 4)$      & $30$ \\ \hline
    $5$         & One 5-cycle                     & $(1\ 2\ 3\ 4\ 5)$   & $24$ \\ \hline
  \end{tabular}
  \caption{\label{tabS5}Conjugacy classes in $S_5$.}
\end{table}

\begin{align}
  \mathbb{E}_{\ket{\psi}\sim\mathrm{Haar}}\bra{\psi}O\ket{\psi}^5
  &= \frac{(D-1)!}{(D+4)!}
  \Bigl[
    (\mathrm{Tr}[O])^5
    + 10(\mathrm{Tr}[O])^3\mathrm{Tr}[O^2]
    + 15\,\mathrm{Tr}[O](\mathrm{Tr}[O^2])^2 \nonumber\\
  &\quad
    + 20(\mathrm{Tr}[O])^2\mathrm{Tr}[O^3]
    + 20\,\mathrm{Tr}[O^2]\,\mathrm{Tr}[O^3]
    + 30\,\mathrm{Tr}[O]\,\mathrm{Tr}[O^4]
    + 24\,\mathrm{Tr}[O^5]
  \Bigr].
\end{align}

\subsection{Case: \texorpdfstring{$k=6$}{k=6}}
\label{sec:k6}

\begin{align}
  \mathbb{E}_{\ket{\psi}\sim\mathrm{Haar}}\bra{\psi}O\ket{\psi}^6
  = \frac{1}{\binom{D+5}{6}}\mathrm{Tr}\!\left[O^{\otimes 6}P_{\mathrm{sym}}^{(D,6)}\right].
\end{align}
The conjugacy classes of $S_6$ are listed in Table~\ref{tabS6}~\cite{SGS6}.

\begin{table}[!ht]
  \centering
  \begin{tabular}{|c|c|c|c|}
    \hline
    \textbf{Partition} & \textbf{Cycle type} & \textbf{Representative} & \textbf{Class size} \\ \hline
    $1+1+1+1+1+1$ & Identity                              & $()$                    & $1$   \\ \hline
    $2+1+1+1+1$   & One transposition                     & $(1\ 2)$                & $15$  \\ \hline
    $2+2+1+1$     & Two transpositions                    & $(1\ 2)(3\ 4)$          & $45$  \\ \hline
    $2+2+2$       & Three transpositions                  & $(1\ 2)(3\ 4)(5\ 6)$    & $15$  \\ \hline
    $3+1+1+1$     & One 3-cycle                           & $(1\ 2\ 3)$             & $40$  \\ \hline
    $3+2+1$       & One 3-cycle, one transposition        & $(1\ 2\ 3)(4\ 5)$       & $120$ \\ \hline
    $3+3$         & Two 3-cycles                          & $(1\ 2\ 3)(4\ 5\ 6)$    & $40$  \\ \hline
    $4+1+1$       & One 4-cycle                           & $(1\ 2\ 3\ 4)$          & $90$  \\ \hline
    $4+2$         & One 4-cycle, one transposition        & $(1\ 2\ 3\ 4)(5\ 6)$    & $90$  \\ \hline
    $5+1$         & One 5-cycle                           & $(1\ 2\ 3\ 4\ 5)$       & $144$ \\ \hline
    $6$           & One 6-cycle                           & $(1\ 2\ 3\ 4\ 5\ 6)$    & $120$ \\ \hline
  \end{tabular}
  \caption{\label{tabS6}Conjugacy classes in $S_6$.}
\end{table}

\begin{align}
  \mathbb{E}_{\ket{\psi}\sim\mathrm{Haar}}\bra{\psi}O\ket{\psi}^6
  &= \frac{(D-1)!}{(D+5)!}
  \Bigl[
    (\mathrm{Tr}[O])^6
    + 15(\mathrm{Tr}[O])^4\mathrm{Tr}[O^2]
    + 45(\mathrm{Tr}[O])^2(\mathrm{Tr}[O^2])^2
    + 15(\mathrm{Tr}[O^2])^3 \nonumber\\
  &\quad
    + 40(\mathrm{Tr}[O])^3\mathrm{Tr}[O^3]
    + 120\,\mathrm{Tr}[O]\,\mathrm{Tr}[O^2]\,\mathrm{Tr}[O^3]
    + 40(\mathrm{Tr}[O^3])^2 \nonumber\\
  &\quad
    + 90(\mathrm{Tr}[O])^2\mathrm{Tr}[O^4]
    + 90\,\mathrm{Tr}[O^2]\,\mathrm{Tr}[O^4]
    + 144\,\mathrm{Tr}[O]\,\mathrm{Tr}[O^5]
    + 120\,\mathrm{Tr}[O^6]
  \Bigr].
\end{align}

\section{Robustness to Rare Large-Gradient Events}
\label{app:robustness}

Measurement normalization involves division by the norm of the measurement-output vector and can therefore occasionally produce large gradients when this norm becomes small. To examine whether the enhanced gradient variance observed with normalization is dominated by a small number of such extreme events, we repeat the gradient-variance analysis after independently removing, for each circuit configuration, the 1\% of samples with the largest absolute gradient magnitudes. No gradient clipping or $\epsilon$-stabilized denominator is used in either the original or trimmed calculations.

\subsection{Random Parameterized Quantum Circuits}

\begin{figure}[t]
    \centering
    \includegraphics[width=\textwidth]{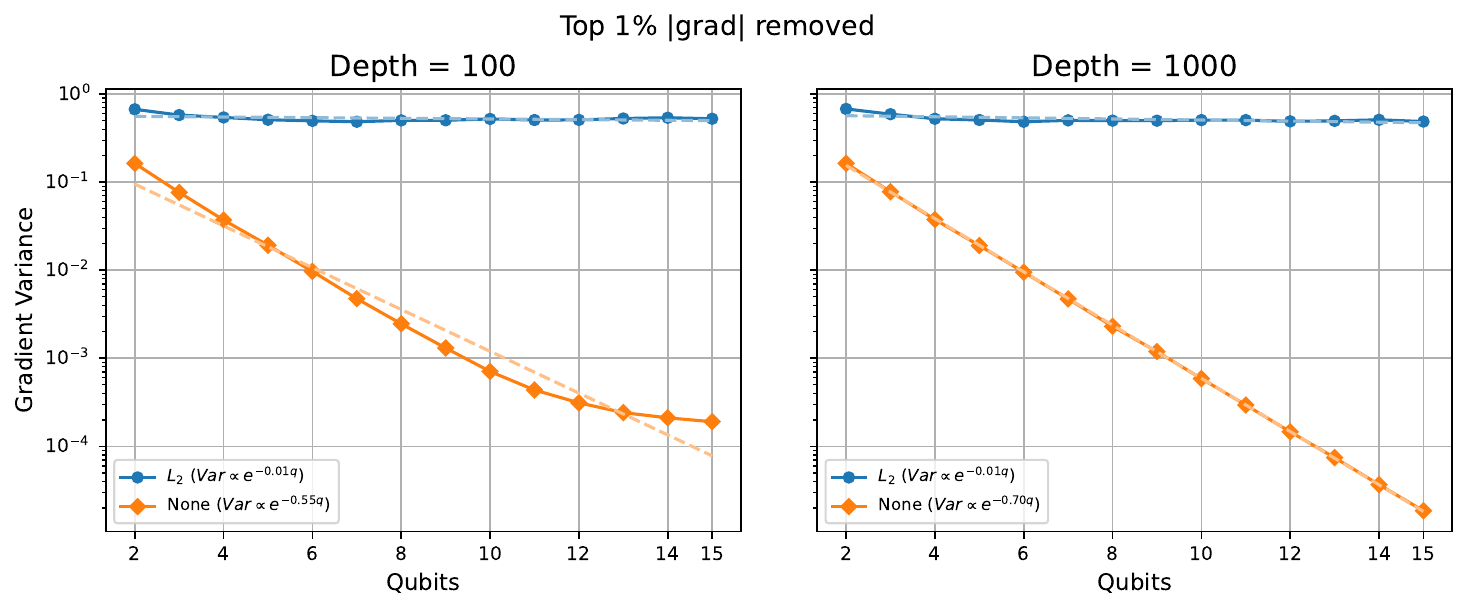}
    \caption{\textbf{Robustness of RPQC gradient-variance scaling to rare large-gradient events.} Gradient variance is evaluated after independently removing the 1\% of samples with the largest absolute gradient magnitudes for each qubit number. Results are shown for circuit depths $d=100$ (left) and $d=1000$ (right). The $L_2$-normalized objective retains an approximately size-independent gradient variance after trimming, whereas the unnormalized objective continues to exhibit strong exponential suppression with increasing qubit number.}
    \label{fig:supp_rpqc_trimmed}
\end{figure}

Figure~\ref{fig:supp_rpqc_trimmed} shows the gradient variance of the RPQC after removing the largest 1\% of samples ranked by absolute gradient magnitude. For $L_2$ normalization, the gradient variance remains approximately independent of system size at both $d=100$ and $d=1000$, with fitted scalings $\mathrm{Var}\propto e^{-0.01q}$ for both depths. In contrast, the unnormalized objective retains a strong exponential decay, with $\mathrm{Var}\propto e^{-0.55q}$ at $d=100$ and $\mathrm{Var}\propto e^{-0.70q}$ at $d=1000$. These scaling behaviors are consistent with those obtained from the complete gradient samples, demonstrating that the approximately size-independent gradient variance under $L_2$ normalization is not driven solely by the rare largest-gradient events.

\subsection{Measurement-Normalized Variational Quantum Circuits}

\begin{figure}[t]
    \centering
    \includegraphics[width=\textwidth]{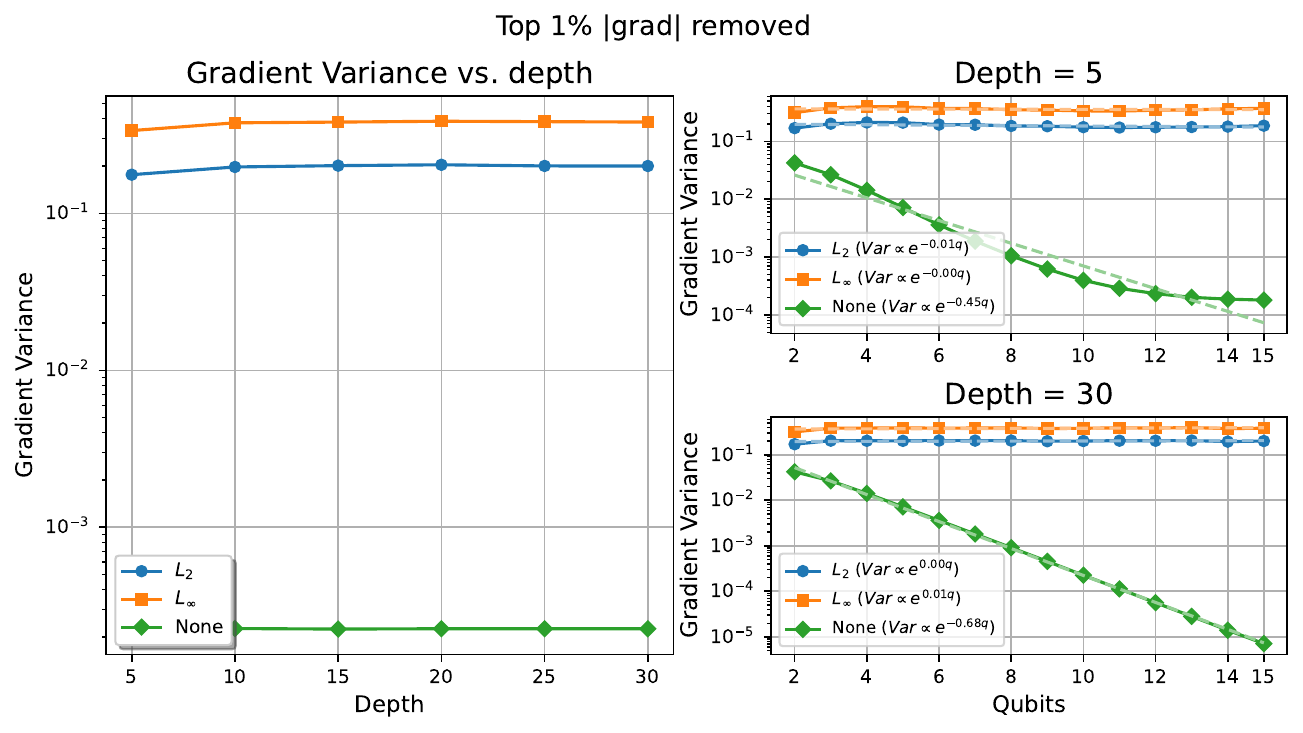}
    \caption{\textbf{Robustness of MNVQC gradient-variance scaling to rare large-gradient events.} Gradient variance is recomputed after independently removing the 1\% of samples with the largest absolute gradient magnitudes for each circuit configuration. \textbf{(Left)} Gradient variance as a function of circuit depth. The normalized schemes retain substantially larger variance than the unnormalized configuration. \textbf{(Right)} Gradient variance as a function of qubit number for depths $d=5$ (top) and $d=30$ (bottom). Both $L_2$ and $L_\infty$ normalization remain approximately independent of system size after trimming, whereas the unnormalized model retains strong exponential gradient suppression.}
    \label{fig:supp_mnvqc_trimmed}
\end{figure}

We perform the same robustness analysis for the MNVQC. Figure~\ref{fig:supp_mnvqc_trimmed} shows the gradient variance after removing the largest 1\% of absolute-gradient samples. Across the examined circuit depths, both $L_2$ and $L_\infty$ normalization maintain substantially larger gradient variance than the unnormalized model. Moreover, the qubit-number scaling remains approximately flat for both normalized schemes: at $d=5$, the fitted scalings are $\mathrm{Var}\propto e^{-0.01q}$ for $L_2$ and $\mathrm{Var}\propto e^{-0.00q}$ for $L_\infty$, while at $d=30$ they are approximately $\mathrm{Var}\propto e^{0.00q}$ and $\mathrm{Var}\propto e^{-0.01q}$, respectively. In contrast, the unnormalized model continues to exhibit pronounced exponential suppression, with fitted scalings $\mathrm{Var}\propto e^{-0.45q}$ at $d=5$ and $\mathrm{Var}\propto e^{-0.68q}$ at $d=30$. Thus, removal of the largest-gradient tail does not qualitatively alter the system-size dependence observed in the full MNVQC analysis.

\bibliographystyle{apsrev4-2}
\bibliography{ref}

\end{document}